\documentclass[10pt,letterpaper,twocolumn]{article}

\usepackage{preamble-paper}
\usepackage{microtype}
\titlespacing*{\section}      {0pt}{1.4ex plus 0.4ex minus 0.2ex}{0.7ex plus 0.2ex}
\titlespacing*{\subsection}   {0pt}{1.0ex plus 0.3ex minus 0.2ex}{0.35ex plus 0.1ex}

\newcommand{\aspen}{ASPEN}
\newcommand{\dfn}{DeepFilterNet3}
\newcommand{\atennuate}{aTENNuate}
\newcommand{\slowfast}{SlowFast-SSM}
\newcommand{\gtcrn}{GTCRN}

\title{\aspen{}: Verified-Latency Speech Enhancement\\from Zero to Eight Milliseconds}

\author{Adam S. Rowell\\
{\normalsize\upshape Analog Devices, Inc.}\\
{\normalsize\upshape\ttfamily adam.rowell@analog.com}}

\date{}

\begin{document}

\maketitle
\thispagestyle{empty}

\begin{abstract}
\noindent Hearing aids and hear-through earbuds must enhance speech within a few milliseconds, yet the frame-based enhancers we compare run at 20\,ms or more. With one window for analysis and synthesis, a shorter delay means coarser frequency resolution. We present \aspen{}, a family of enhancers built on weighted overlap-add with asymmetric windows, in which a long analysis window fixes the frequency resolution and the synthesis window alone sets the latency. One front end serves separately trained models at 0, 3.875 and 7.875\,ms, with a 15.875\,ms model as an upper reference. Every latency is verified by perturbing future input and requiring bit-exact earlier output, a test we also apply to published baselines. On VoiceBank-DEMAND a 1.40\,M-parameter model at 7.875\,ms leads both 32\,ms baselines on every metric, though three longer-latency streaming baselines keep a PESQ lead. At an equal training budget a 438\,k model at 3.875\,ms scores above a 0\,ms model 20 times its size. Out of domain, an 8.85\,M model at 7.875\,ms leads every baseline on PESQ-WB and SI-SDR on DNS2020 without reverberation, and on SI-SDR on EARS-WHAM. In fixed point, two band-shared models at 7.875\,ms complete each frame within its period on an Alif Ensemble E8 microcontroller.

\end{abstract}

\section{Introduction}
\label{sec:intro}

A hearing aid that delays its output by more than a few milliseconds causes audible comb filtering, because the processed signal mixes with sound that reaches the eardrum directly through the vent~\cite{stone2008tolerable}. Studies with hearing-aid users place the tolerable delay in the low milliseconds~\cite{agnew2000hearing}, and hear-through earbuds share the constraint.

Deep speech enhancers rarely run in this range. DeepFilterNet has 40\,ms of latency~\cite{dfn2,dfn}, aTENNuate 46.5\,ms~\cite{atennuate} and GTCRN 32\,ms~\cite{gtcrn}, and the strongest systems on VoiceBank-DEMAND, among them MP-SENet~\cite{mpsenet}, SEMamba~\cite{semamba} and PrimeK-Net~\cite{primeknet}, process whole utterances. Most frame-based systems use one window for analysis and synthesis, so a shorter latency forces a shorter window and coarser frequency resolution. LaCo-SENet instead makes latency configurable through asymmetric temporal padding~\cite{laco}, and SlowFast-SSM reaches a single sample of latency by modulating a sample-rate filter from a slower path~\cite{cheng2024slowfast}. To our knowledge, none of these works tests its latency claim empirically.

\aspen{} uses separate windows for analysis and synthesis. It is a family of speech enhancers built on weighted overlap-add, in which a long analysis window provides fine frequency resolution and a short synthesis window sets the delay. Asymmetric windows are known from low-delay noise reduction~\cite{mauler2007,loellmann2007} and neural enhancement~\cite{wang2023lowlatency}, and \aspen{} adds an exact zero-latency form and a test of the latency. The algorithmic latency is $(S-2)/f_s$ for a synthesis window of $S$ samples, independent of the analysis length and the hop. One front end therefore serves separately trained models at 0, 3.875 and 7.875\,ms with the same frequency resolution, and we add a 15.875\,ms model as an upper reference. Within this structure we compare two estimator layouts, a per-bin network and a band-shared state-space model, which differ in how often each weight is reused per frame. Reuse matters on hearing devices, where fetching a weight from memory costs more energy than computing with it~\cite{horowitz2014}, and we time both layouts on an Alif Ensemble E8 (\sect{sec:deploy}).

\begin{figure*}[t]
\centering
\begin{tikzpicture}[
    block/.style   ={rectangle, draw, thick, rounded corners=1pt, minimum width=1.35cm,
                     minimum height=0.80cm, align=center, font=\footnotesize, inner sep=2pt},
    term/.style    ={align=center, font=\footnotesize, inner sep=1pt},
    arrow/.style   ={->, >=Latex, thick},
    dasharrow/.style={->, >=Latex, thick, dashed},
    note/.style    ={font=\scriptsize, align=left, inner sep=1pt}
]

\draw[gray!45, thin] (10.40,0.05) -- (10.40,4.05);

\node[term]                        (xin)  at (0.28, 1.30) {$x[t]$};
\node[block, fill=dspcolor!14]     (awin) at (1.60, 1.30) {$\odot\,a$\\$A{=}512$};
\node[block, fill=dspcolor!10, minimum width=1.1cm] (fft) at (3.20, 1.30) {rFFT};
\node[block, fill=interpcolor!30, minimum width=1.0cm] (mask) at (4.70, 1.30) {$\odot\,G_m$};
\node[block, fill=dspcolor!10, minimum width=1.1cm] (ifft) at (6.20, 1.30) {irFFT};
\node[block, fill=dspcolor!14, minimum width=1.9cm] (ola) at (8.05, 1.30) {$\odot\,s$, add\\hop $H$};
\node[term]                        (yout) at (9.75, 1.30) {$y[t]$};

\draw[arrow, dspcolor]   (xin)  -- (awin);
\draw[arrow, dspcolor]   (awin) -- (fft);
\draw[arrow, dspcolor]   (fft)  -- (mask);
\draw[arrow, dspcolor]   (mask) -- (ifft);
\draw[arrow, dspcolor]   (ifft) -- (ola);
\draw[arrow, audiocolor] (ola)  -- (yout);

\node[block, fill=nncolor!18, minimum width=4.4cm, minimum height=0.9cm] (tcn)
      at (4.60, 3.05) {band-shared SSM \emph{or} per-bin TCN\\causal, one pass per $H$ samples ($16$ at 0\,ms)};
\draw[arrow, nncolor] (fft.north) -- (3.20, 2.60);
\draw[dasharrow, interpcolor!85!black] (5.60, 2.60) -- (5.60, 2.15)
      -- (4.70, 2.15) -- (mask.north);
\node[note, anchor=west, gray!75!black] at (5.78, 2.30) {257 bounded complex gains};

\node[font=\footnotesize\bfseries, nncolor, anchor=south] at (4.60, 3.62)
      {estimator: every learned weight};
\node[font=\footnotesize\bfseries, dspcolor, anchor=west] at (0.10, 0.02)
      {audio path: sample rate, fixed DSP};

\draw[decorate, decoration={brace, amplitude=3pt, mirror, raise=2pt}, dspcolor]
      (awin.south west) -- (awin.south east);
\node[note, anchor=north, align=center, dspcolor] at (1.60, 0.68)
      {$A$: resolution};
\draw[decorate, decoration={brace, amplitude=3pt, mirror, raise=2pt}, dspcolor]
      (ola.south west) -- (ola.south east);
\node[note, anchor=north, align=center, dspcolor] at (8.05, 0.68)
      {$S$: latency $=(S{-}2)/f_s$};

\node[font=\footnotesize\bfseries, anchor=south] at (13.90, 3.98)
      {one analysis span, four synthesis windows};

\draw[dashed, gray!80!black, thick] (16.90, 0.02) -- (16.90, 3.90);
\node[font=\scriptsize, gray!75!black, rotate=90] at (17.18, 1.95)
      {newest input read};

\draw[dspcolor, thick, fill=dspcolor!18]
  (10.912,3.380) -- (11.005,3.380) -- (11.099,3.380) -- (11.193,3.380) -- (11.287,3.380) --
  (11.380,3.380) -- (11.474,3.380) -- (11.568,3.381) -- (11.662,3.381) -- (11.767,3.381) --
  (11.861,3.382) -- (11.955,3.382) -- (12.048,3.383) -- (12.142,3.384) -- (12.236,3.386) --
  (12.330,3.387) -- (12.423,3.389) -- (12.517,3.392) -- (12.623,3.395) -- (12.716,3.399) --
  (12.810,3.403) -- (12.904,3.408) -- (12.998,3.413) -- (13.091,3.420) -- (13.185,3.427) --
  (13.279,3.435) -- (13.373,3.444) -- (13.478,3.456) -- (13.572,3.467) -- (13.666,3.480) --
  (13.759,3.493) -- (13.853,3.507) -- (13.947,3.523) -- (14.041,3.539) -- (14.134,3.557) --
  (14.228,3.575) -- (14.334,3.596) -- (14.427,3.615) -- (14.521,3.635) -- (14.615,3.656) --
  (14.709,3.676) -- (14.802,3.697) -- (14.896,3.717) -- (14.990,3.737) -- (15.084,3.756) --
  (15.189,3.777) -- (15.283,3.794) -- (15.377,3.810) -- (15.470,3.825) -- (15.564,3.839) --
  (15.658,3.850) -- (15.752,3.860) -- (15.845,3.868) -- (15.939,3.874) -- (16.045,3.878) --
  (16.138,3.880) -- (16.232,3.877) -- (16.326,3.864) -- (16.420,3.841) -- (16.513,3.808) --
  (16.607,3.763) -- (16.701,3.703) -- (16.795,3.620) -- (16.900,3.435) --
  (16.900,3.380) -- (10.912,3.380) -- cycle;
\node[note, anchor=west, dspcolor] at (10.90, 3.14) {$A{=}512$ in all four};

\draw[interpcolor!70!black, thick, fill=interpcolor!35]
  (13.912,2.520) -- (13.970,2.523) -- (14.029,2.532) -- (14.087,2.545) -- (14.146,2.563) --
  (14.205,2.583) -- (14.263,2.605) -- (14.322,2.628) -- (14.380,2.653) -- (14.439,2.678) --
  (14.498,2.704) -- (14.556,2.729) -- (14.615,2.754) -- (14.673,2.778) -- (14.732,2.800) --
  (14.791,2.822) -- (14.849,2.842) -- (14.908,2.861) -- (14.966,2.877) -- (15.025,2.892) --
  (15.084,2.905) -- (15.142,2.917) -- (15.201,2.925) -- (15.259,2.932) -- (15.318,2.937) --
  (15.377,2.940) -- (15.435,2.940) -- (15.494,2.938) -- (15.552,2.933) -- (15.611,2.927) --
  (15.670,2.918) -- (15.728,2.907) -- (15.787,2.893) -- (15.845,2.878) -- (15.904,2.861) --
  (15.962,2.843) -- (16.021,2.823) -- (16.080,2.802) -- (16.138,2.780) -- (16.197,2.757) --
  (16.255,2.733) -- (16.314,2.709) -- (16.373,2.685) -- (16.431,2.661) -- (16.490,2.638) --
  (16.548,2.616) -- (16.607,2.594) -- (16.666,2.575) -- (16.724,2.557) -- (16.783,2.541) --
  (16.841,2.529) -- (16.900,2.521) --
  (16.900,2.520) -- (13.912,2.520) -- cycle;
\fill[audiocolor] (13.923,2.520) circle (1.7pt);
\draw[<->, >=Latex, audiocolor!80!black] (13.923,2.320) -- (16.900,2.320);
\node[note, anchor=east, align=right] at (13.75, 2.62) {$S{=}256$\\$15.875$\,ms};

\draw[interpcolor!70!black, thick, fill=interpcolor!35]
  (15.412,1.720) -- (15.435,1.721) -- (15.459,1.725) -- (15.494,1.734) -- (15.517,1.742) --
  (15.552,1.759) -- (15.576,1.772) -- (15.611,1.794) -- (15.634,1.811) -- (15.670,1.838) --
  (15.693,1.857) -- (15.728,1.886) -- (15.752,1.907) -- (15.787,1.937) -- (15.810,1.957) --
  (15.845,1.987) -- (15.869,2.006) -- (15.904,2.034) -- (15.927,2.051) -- (15.962,2.074) --
  (15.986,2.088) -- (16.021,2.106) -- (16.045,2.116) -- (16.080,2.128) -- (16.103,2.134) --
  (16.138,2.139) -- (16.162,2.140) -- (16.197,2.138) -- (16.220,2.136) -- (16.255,2.128) --
  (16.279,2.122) -- (16.314,2.109) -- (16.337,2.099) -- (16.373,2.082) -- (16.396,2.069) --
  (16.431,2.047) -- (16.455,2.032) -- (16.490,2.007) -- (16.513,1.989) -- (16.548,1.962) --
  (16.572,1.943) -- (16.607,1.915) -- (16.630,1.896) -- (16.666,1.867) -- (16.689,1.848) --
  (16.724,1.821) -- (16.748,1.804) -- (16.783,1.779) -- (16.806,1.764) -- (16.841,1.745) --
  (16.865,1.734) -- (16.900,1.722) --
  (16.900,1.720) -- (15.412,1.720) -- cycle;
\fill[audiocolor] (15.423,1.720) circle (1.7pt);
\draw[<->, >=Latex, audiocolor!80!black] (15.423,1.520) -- (16.900,1.520);
\node[note, anchor=east, align=right] at (15.25, 1.82) {$S{=}128$\\$7.875$\,ms};

\draw[interpcolor!70!black, thick, fill=interpcolor!35]
  (16.162,0.920) -- (16.173,0.921) -- (16.185,0.924) -- (16.197,0.929) -- (16.209,0.936) --
  (16.232,0.956) -- (16.244,0.969) -- (16.255,0.983) -- (16.267,0.998) -- (16.291,1.032) --
  (16.302,1.051) -- (16.314,1.071) -- (16.326,1.091) -- (16.349,1.131) -- (16.361,1.152) --
  (16.373,1.172) -- (16.384,1.192) -- (16.408,1.230) -- (16.420,1.247) -- (16.431,1.264) --
  (16.443,1.279) -- (16.455,1.293) -- (16.478,1.315) -- (16.490,1.324) -- (16.502,1.331) --
  (16.513,1.336) -- (16.537,1.340) -- (16.548,1.339) -- (16.560,1.337) -- (16.572,1.334) --
  (16.595,1.323) -- (16.607,1.315) -- (16.619,1.305) -- (16.630,1.295) -- (16.654,1.270) --
  (16.666,1.256) -- (16.677,1.241) -- (16.689,1.225) -- (16.701,1.208) -- (16.724,1.173) --
  (16.736,1.154) -- (16.748,1.135) -- (16.759,1.116) -- (16.783,1.078) -- (16.795,1.059) --
  (16.806,1.041) -- (16.818,1.023) -- (16.841,0.989) -- (16.853,0.973) -- (16.865,0.959) --
  (16.877,0.946) -- (16.900,0.926) --
  (16.900,0.920) -- (16.162,0.920) -- cycle;
\fill[audiocolor] (16.173,0.920) circle (1.7pt);
\draw[<->, >=Latex, audiocolor!80!black] (16.173,0.720) -- (16.900,0.720);
\node[note, anchor=east, align=right] at (16.00, 1.02) {$S{=}64$\\$3.875$\,ms};

\draw[interpcolor!60!black, line width=2.4pt] (16.900,0.120) -- (16.900,0.560);
\fill[audiocolor] (16.900,0.120) circle (1.7pt);
\node[note, anchor=east, align=right] at (16.74, 0.22) {$S{=}2$\\$0$\,ms};

\end{tikzpicture}
\caption{\textbf{Left}: the \aspen{} signal path. All learned weights are in the estimator, which runs once per hop, or every 16 samples at 0\,ms. The rest is fixed signal processing. \textbf{Right}: the four geometries on one time scale. All read the same 512-sample span. The dot marks the first output sample a frame writes, and the arrow to the newest input sample (dashed line) is the algorithmic latency, which only $S$ changes.}
\label{fig:system}
\end{figure*}
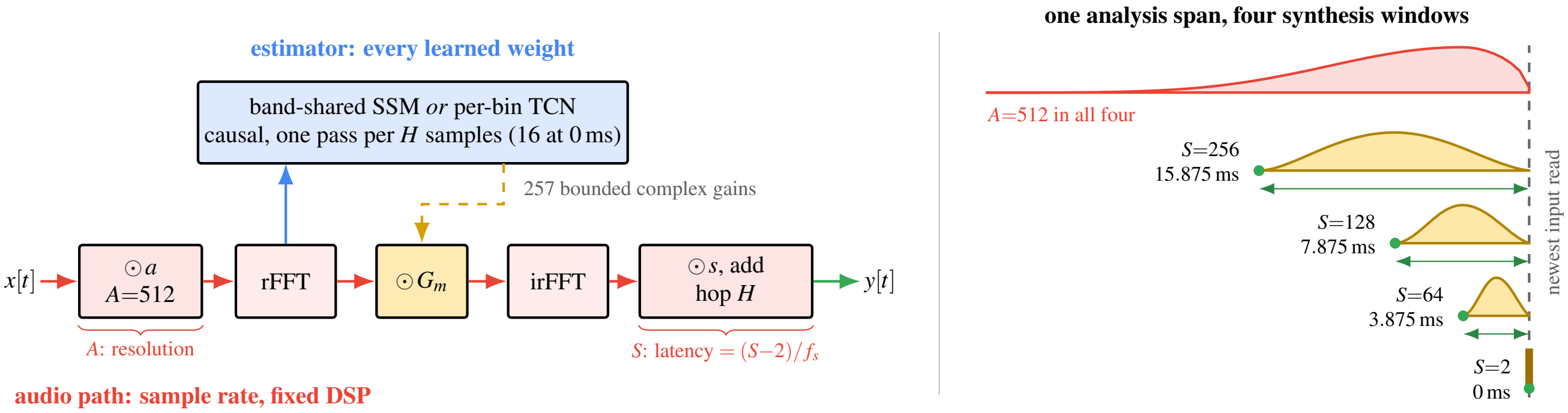

We make three contributions.
\begin{itemize}[leftmargin=*,nosep]
\item One asymmetric overlap-add structure covers 0 to 15.875\,ms of latency at one frequency resolution. Our main model, at 7.875\,ms with 1.40\,M parameters, leads both 32\,ms baselines on every VoiceBank-DEMAND metric, and out of domain the 15.875\,ms model leads every compared system on DNS2020 without reverberation and on SI-SDR on EARS-WHAM.
\item We map quality across model size and latency at an equal training budget. A 438\,k model at 3.875\,ms scores above an 8.85\,M model at 0\,ms, 20 times its size. Below a few hundred thousand parameters the better model is one network shared across 32 frequency bands, which reuses each weight 32 times per frame.
\item We introduce a latency test that needs only a system's input and output. It perturbs future input and requires bit-exact earlier output, and we apply it to every \aspen{} model and to published systems near our latency range (\tab{tab:verify}).
\end{itemize}

\section{The \aspen{} structure}
\label{sec:method}

An \aspen{} system is a fixed overlap-add path, whose synthesis window sets the latency, with gains from a learned estimator (\fig{fig:system}).

\subsection{Asymmetric overlap-add}
\label{sec:wola}

Each \aspen{} system filters in the short-time frequency domain by weighted overlap-add (WOLA). An analysis window $a$ of length $A$, a synthesis window $s$ of length $S \le A$ and a hop $H$ define the frames. Frame $m$ reads the $A$ input samples ending at $x[mH-1]$. An estimator produces a bounded complex gain $G_m[k]$ for each of the $A/2+1$ bins, and the inverse transform writes the $S$ output samples $[mH-S,\,mH)$. Perfect reconstruction depends only on the product of $s$ with the last $S$ samples of $a$~\cite{mauler2007}, so a long analysis window can pair with a short synthesis window. Windows built from a periodic Hann prototype have $s[0]=0$, which gives an algorithmic latency of
\begin{equation}
D \;=\; S-2 \ \text{samples},
\qquad \text{latency} \;=\; \frac{S-2}{f_s}\,.
\label{eq:latency}
\end{equation}
Neither $A$ nor $H$ appears in \eq{eq:latency}, so frequency resolution, update rate and delay can be set independently. The four geometries used here (\tab{tab:geom}, \fig{fig:system}) all have $A{=}512$ at 16\,kHz.

At $S{=}2$ and $H{=}1$ the structure reduces exactly to a causal FIR filter of length $A$. Its taps are the analysis window times the reversed inverse transform of the gain, so a spectral estimator drives a zero-latency filter without computing a transform per sample. The 0\,ms models refresh the taps every 16 samples and cross-fade between consecutive tap sets.

\begin{table}[t]
\centering
\caption{The four \aspen{} geometries ($A{=}512$, 16\,kHz). Cost covers the audio path and excludes the estimator.}
\label{tab:geom}
\setlength{\tabcolsep}{5pt}
\begin{tabular}{@{}llrrrr@{}}
\toprule
\textbf{Class} & \textbf{Latency} & $S$ & $H$ & $D$ & \textbf{MMAC/s} \\
\midrule
L0  & $0$\,ms       &   2 &  1 &   0 & 26.6 \\
L4  & $3.875$\,ms   &  64 & 16 &  62 & 10.4 \\
L8  & $7.875$\,ms   & 128 & 32 & 126 &  5.2 \\
L16 & $15.875$\,ms  & 256 & 64 & 254 &  2.6 \\
\bottomrule
\end{tabular}
\end{table}

\subsection{Estimators}
\label{sec:families}

We compare two estimator layouts that differ in weight reuse, the number of times each weight is used per frame. A streaming accelerator fetches every weight once per frame, so higher reuse means less memory traffic for the same computation. Reuse is about 1 for the per-bin TCN and 32 for the band-shared SSM (\tab{tab:cost}). Both layouts read the same features, per-frame log-magnitude spectra normalized across frequency, and output one complex gain per bin and hop. Bounding the gain magnitude by rescaling keeps the output stable under estimation error.

\textbf{Per-bin TCN.} A causal dilated temporal convolutional network (TCN)~\cite{bai2018} maps all 257 bins to $C$ channels and processes them in depthwise-separable blocks whose dilations cycle from 1 to 128. We train this layout from 39\,k to 8.85\,M parameters.

\textbf{Band-shared SSM.} A fixed ERB-spaced filterbank averages the 257 bins into $K{=}32$ bands. Each block mixes neighboring bands with a short convolution and runs a diagonal state-space layer (S4D)~\cite{s4,s4d} along time, with one set of weights shared by all bands. The band gains are interpolated back to 257 bins. In a matched two-by-two comparison at 48 to 58\,k parameters and 100\,k steps, the SSM and band sharing together add 0.196 PESQ-NB, where the SSM alone adds 0.068 and sharing alone costs 0.019. In exchange for its reuse, the band-shared layout needs more state memory per parameter, 160\,KiB at 53\,k parameters.

\begin{table}[t]
\centering
\caption{Cost of the two estimator layouts at 7.875\,ms (500 frames/s). Reuse is multiply-accumulates per frame divided by parameter count. State persists between frames, counted in 16-bit words, and is listed for the widest per-bin graph, where it is largest.}
\label{tab:cost}
\setlength{\tabcolsep}{4pt}
\begin{tabular}{@{}lrrrr@{}}
\toprule
\textbf{Layout} & \textbf{Params} & \textbf{Reuse} & \textbf{MMAC/s} & \textbf{State} \\
\midrule
per-bin TCN     & 39\,k   & 0.97 & 19    & -- \\
                & 1.40\,M & 0.98 & 689   & -- \\
                & 8.85\,M & 0.99 & 4{,}392 & 1.0\,MiB \\
\midrule
band-shared SSM & 53\,k   & 31.9 & 843   & 160\,KiB \\
                & 452\,k  & 31.6 & 7{,}143 & 216\,KiB \\
\bottomrule
\end{tabular}
\end{table}

\subsection{Verified latency}
\label{sec:latverify}

We test latency from a system's input and output alone. A system has algorithmic latency $L$ if each output sample $t$ depends only on input up to $t+L$, so we process two copies of an utterance that differ only after a split point $\sigma$ and require the outputs to agree bit for bit up to $\sigma-L$. We sweep $\sigma$ over 1{,}333 positions, and every run includes a 0\,ms control that must fail. A control one sample tighter than the claim also fails. For a 7.875\,ms \aspen{} export the difference is exactly zero at 126 samples and $5.7{\times}10^{-8}$ at 125, over 64 split points.

During development the test caught a normalization layer that read the whole utterance and an FFT-based state-space evaluation that leaked in floating point, neither of which showed in the quality scores. Every checkpoint in this paper carries its own certificate.

Applied to published systems near our latency range (\tab{tab:verify}), the test confirms the stated latency of \gtcrn{}, DTLN~\cite{dtln}, NSNet2~\cite{nsnet2} and our \slowfast{} reimplementation. \dfn{} runs at 48\,kHz, and the resamplers our 16\,kHz harness wraps around it read 6.375\,ms ahead. With that term discounted it verifies at 39.4\,ms, within its stated 40\,ms. LaCo-SENet states 12.5\,ms, the center delay of its 400-sample analysis window. Its symmetric synthesis window adds an equal term, so \eq{eq:latency} gives 24.875\,ms for its published geometry. It also expects unit-RMS input, and the whole-utterance scaling that supplies it makes every output sample depend on the whole input. With that scaling removed it verifies at 24.8125\,ms, one sample inside \eq{eq:latency}. Offline systems such as CMGAN have no finite latency.

\begin{table}[t]
\centering
\caption{Stated and verified algorithmic latency (tolerance 0.0, 1{,}333 split points). $a$: after discounting the 6.375\,ms of our harness's 16/48\,kHz resamplers. $b$: \eq{eq:latency} for its published geometry. Without its whole-utterance RMS scaling it verifies at 24.8125\,ms.}
\label{tab:verify}
\setlength{\tabcolsep}{5pt}
\begin{tabular}{@{}lrr@{}}
\toprule
\textbf{System} & \textbf{Stated} & \textbf{Verified} \\
\midrule
\aspen{} (all models) & 0--15.875\,ms & = stated \\
GTCRN        & 32\,ms   & = stated \\
DTLN         & 32\,ms   & = stated \\
NSNet2       & 20\,ms   & = stated \\
\slowfast{} (reimpl.) & 0.0625\,ms & = stated \\
\dfn{}       & 40\,ms   & = stated$^{a}$ \\
LaCo-SENet   & 12.5\,ms & 24.875\,ms$^{b}$ \\
\bottomrule
\end{tabular}
\end{table}

\begin{table*}[t]
\centering
\caption{Comparison on the 824-file VoiceBank-DEMAND test set. \aspen{} latencies are verified. Baseline latencies are as stated, except LaCo-SENet (\tab{tab:verify}). $*$: trained on the VoiceBank-DEMAND training pairs. $\ddagger$: our reimplementation. GMAC/s counts matrix products and convolutions and omits fused recurrent layers. Bold marks the best streaming result among systems not trained on the benchmark pairs, and the name of our main model. \aspen{} rows are our main model at each latency, our largest model and the 15.875\,ms ceiling, all at 400\,k steps, and our smallest model, at 200\,k.}
\label{tab:baselines}
\setlength{\tabcolsep}{4.6pt}
\begin{tabular}{@{}llrrrrrr@{}}
\toprule
\textbf{System} & \textbf{Latency} & \textbf{Params} & \textbf{GMAC/s} & \textbf{PESQ-NB} & \textbf{PESQ-WB} & \textbf{SI-SDR} & \textbf{SCOREQ} \\
\midrule
Noisy input & -- & -- & -- & 2.879 & 1.968 & 8.45 & 3.217 \\
\midrule
\multicolumn{8}{@{}l}{\itshape Offline, for reference} \\
CMGAN~\cite{cmgan}$^{*}$           & offline & 1.83\,M & 34.61 & 3.917 & 3.407 & 20.22 & 4.365 \\
MetricGAN+~\cite{metricganp}$^{*}$ & offline & 1.90\,M & 0.01  & 3.672 & 3.176 & 6.44  & 3.865 \\
\midrule
\multicolumn{8}{@{}l}{\itshape Streaming baselines} \\
\slowfast{}~\cite{cheng2024slowfast}$^{*\ddagger}$ & 0.0625\,ms & 96\,k & -- & 3.003 & 2.165 & 16.46 & 3.185 \\
NSNet2~\cite{nsnet2}        & 20\,ms     & --      & --    & 2.811 & 2.073 & 12.90 & 3.616 \\
LaCo-SENet~\cite{laco}$^{*}$ & 24.875\,ms & 1.37\,M & 21.72 & 3.826 & 3.336 & 17.48 & 4.232 \\
\gtcrn{}~\cite{gtcrn}       & 32\,ms     & 48\,k   & 0.03  & 3.135 & 2.429 & 15.49 & 3.846 \\
DTLN~\cite{dtln}            & 32\,ms     & 987\,k  & --    & 3.183 & 2.390 & 17.47 & 3.477 \\
\dfn{}~\cite{dfn}           & 40\,ms     & 2.14\,M & 0.34  & \textbf{3.769} & \textbf{3.162} & 18.95 & \textbf{4.325} \\
\atennuate{}~\cite{atennuate} & 46.5\,ms & 845\,k  & 0.24  & 3.691 & 2.993 & 16.03 & 3.864 \\
\midrule
\multicolumn{8}{@{}l}{\itshape \aspen{} (ours)} \\
1.40\,M per-bin TCN      & 0\,ms      & 1.40\,M & 1.38 & 3.236 & 2.440 & 16.79 & 3.465 \\
1.40\,M per-bin TCN      & 3.875\,ms  & 1.40\,M & 1.38 & 3.471 & 2.780 & 18.23 & 3.939 \\
53\,k band-shared SSM    & 7.875\,ms  & 53\,k   & 0.84 & 3.326 & 2.605 & 17.52 & 3.744 \\
\textbf{1.40\,M per-bin TCN} & 7.875\,ms & 1.40\,M & 0.69 & 3.546 & 2.893 & 18.52 & 4.019 \\
8.85\,M per-bin TCN      & 7.875\,ms  & 8.85\,M & 4.39 & 3.648 & 3.005 & 18.93 & 4.136 \\
8.85\,M per-bin TCN      & 15.875\,ms & 8.85\,M & 2.20 & 3.690 & 3.042 & \textbf{19.01} & 4.146 \\
\bottomrule
\end{tabular}
\end{table*}

\section{Experimental setup}
\label{sec:protocol}

Apart from one ablation (\tab{tab:ablate}), we do not train on the official VoiceBank-DEMAND noisy and clean pairs.

\textbf{Data.} Clean speech combines the VoiceBank-DEMAND training set~\cite{valentini}, 11{,}572 utterances from 28 speakers, with 12{,}000 LibriSpeech utterances~\cite{librispeech}. The two test speakers are excluded and checked by hash. Noise comes from 8{,}911 recordings drawn from the DNS Challenge~\cite{dns5}, MUSAN~\cite{musan}, DEMAND~\cite{demand} and ESC-50~\cite{esc50}, supplemented by synthetic noise in 35\% of mixtures. Mixtures are formed on the fly at SNRs from $-12$ to 20\,dB and levels from $-8$ to $+4$\,dB. One DEMAND noise file is the source recording of the test set's office condition. Excluding all office files changed a matched comparison by 0.004 PESQ-NB.
\label{sec:data}

\textbf{Training.} The loss combines multi-resolution STFT magnitude and complex terms with a small SI-SDR term and a regularizer toward the oracle gain that decays during training. We use AdamW~\cite{adamw} with a one-cycle schedule and batches of 24 two-second segments. All models in \tab{tab:family} train for 200\,k steps, and the per-bin models compared with published systems in \tab{tab:baselines} continue to 400\,k. The 15.875\,ms model uses the L16 geometry and trains for 400\,k steps. For \tab{tab:ood} we also train a variant that runs the 7.875\,ms geometry with four hops of estimator look-ahead, the same 254-sample delay, for up to 600\,k steps on a 7.5-fold larger noise corpus of 67{,}407 files.

\textbf{Evaluation.} We report wideband and narrowband PESQ~\cite{itup862}, SI-SDR and the no-reference score SCOREQ~\cite{scoreq} on all 824 files of the VoiceBank-DEMAND test set at 16\,kHz. Our scoring reproduces published PESQ-WB figures for the noisy input (1.968 against 1.97), \dfn{} (3.162 against 3.17) and LaCo-SENet (3.336 against 3.35).
\label{sec:evaldata}

\textbf{Baselines.} The baselines are the systems of \tab{tab:baselines}. Each runs at the input level it was trained for, chosen on a separate 40-file subset. \dfn{} runs at its native 48\,kHz, and LaCo-SENet receives the unit-RMS input it expects. We use the DNS3-trained \gtcrn{}, since its other checkpoint is trained on the benchmark's own training pairs. No SlowFast-SSM checkpoint is public, so we reimplemented its sample-level configuration (62.5\,\textmu s) and trained it on the VoiceBank-DEMAND training pairs.
\label{sec:conditioning}

\section{Results}
\label{sec:results}

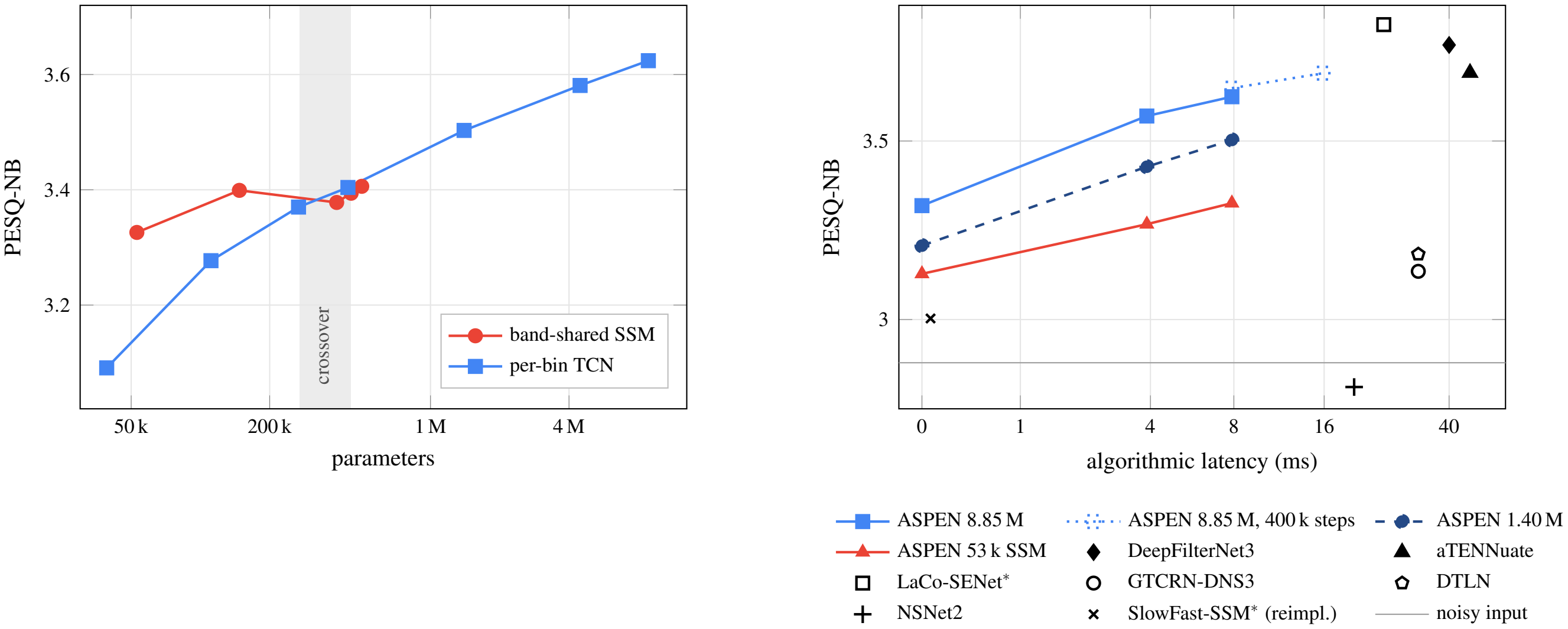
\begin{figure*}[t]
\centering
\begin{tikzpicture}
\begin{axis}[
    width=0.475\textwidth, height=6.1cm,
    xmode=log, log basis x=10,
    xlabel={parameters}, ylabel={PESQ-NB},
    set layers=standard,
    xmin=30000, xmax=13000000, ymin=3.02, ymax=3.72,
    xtick={50000,200000,1000000,4000000},
    xticklabels={50\,k,200\,k,1\,M,4\,M},
    grid=major, grid style={gray!20},
    tick label style={font=\scriptsize},
    label style={font=\footnotesize},
    legend style={font=\scriptsize, at={(0.97,0.05)}, anchor=south east,
                  fill=white, draw=gray!50, inner sep=2pt},
    legend cell align=left
]
\addplot[color=dspcolor, mark=*, thick] coordinates
  {(52922,3.326) (147674,3.399) (391106,3.378)
   (451874,3.394) (502514,3.406)};
\addlegendentry{band-shared SSM}
\addplot[color=nncolor, mark=square*, thick] coordinates
  {(39138,3.091) (111114,3.277) (266914,3.370) (437634,3.404)
   (1399842,3.503) (4469890,3.581) (8851458,3.624)};
\addlegendentry{per-bin TCN}
\begin{pgfonlayer}{axis background}
\fill[gray!15] (axis cs:270000,3.02) rectangle (axis cs:450000,3.72);
\end{pgfonlayer}
\node[font=\scriptsize, gray!60!black, anchor=west, rotate=90]
  at (axis cs:345000,3.045) {crossover};
\end{axis}
\begin{axis}[
    xshift=0.52\textwidth,
    width=0.475\textwidth, height=6.1cm,
    x coord trafo/.code={\pgfmathparse{log10(#1+1)}},
    x coord inv trafo/.code={\pgfmathparse{10^#1-1}},
    xlabel={algorithmic latency (ms)}, ylabel={PESQ-NB},
    xmin=-0.15, xmax=60, ymin=2.75, ymax=3.88,
    xtick={0,1,4,8,16,40},
    xticklabels={0,1,4,8,16,40},
    grid=major, grid style={gray!20},
    tick label style={font=\scriptsize},
    label style={font=\footnotesize},
    legend style={font=\scriptsize, at={(0.5,-0.24)}, anchor=north,
                  fill=none, draw=none, inner sep=0pt},
    legend columns=3, legend cell align=left,
    legend style={/tikz/every even column/.append style={column sep=4pt}}
]
\addplot[color=nncolor, mark=square*, thick] coordinates
  {(0,3.319) (3.875,3.570) (7.875,3.624)};
\addlegendentry{\aspen{} 8.85\,M}
\addplot[color=nncolor, mark=square, thick, dotted] coordinates
  {(7.875,3.648) (15.875,3.690)};
\addlegendentry{\aspen{} 8.85\,M, 400\,k steps}
\addplot[color=nncolor!55!black, mark=*, thick, dashed] coordinates
  {(0,3.207) (3.875,3.428) (7.875,3.503)};
\addlegendentry{\aspen{} 1.40\,M}
\addplot[color=dspcolor, mark=triangle*, thick] coordinates
  {(0,3.128) (3.875,3.267) (7.875,3.326)};
\addlegendentry{\aspen{} 53\,k SSM}
\addplot[color=black, mark=diamond*, only marks, mark size=2.6pt] coordinates
  {(40,3.769)};
\addlegendentry{\dfn{}}
\addplot[color=black, mark=triangle*, only marks, mark size=2.8pt] coordinates
  {(46.5,3.691)};
\addlegendentry{\atennuate{}}
\addplot[color=black, mark=square, only marks, thick] coordinates
  {(24.875,3.826)};
\addlegendentry{LaCo-SENet$^{*}$}
\addplot[color=black, mark=o, only marks, thick] coordinates
  {(32,3.135)};
\addlegendentry{\gtcrn{}-DNS3}
\addplot[color=black, mark=pentagon, only marks, thick] coordinates
  {(32,3.183)};
\addlegendentry{DTLN}
\addplot[color=black, mark=+, only marks, thick, mark size=2.8pt] coordinates
  {(20,2.811)};
\addlegendentry{NSNet2}
\addplot[color=black, mark=x, only marks, thick] coordinates
  {(0.0625,3.003)};
\addlegendentry{\slowfast{}$^{*}$ (reimpl.)}
\addplot[color=gray!75, thin, mark=none] coordinates
  {(-0.15,2.879) (60,2.879)};
\addlegendentry{noisy input}
\end{axis}
\end{tikzpicture}
\caption{\textbf{Left}: PESQ-NB against parameter count for the two estimator layouts at 7.875\,ms. All points train for 200\,k steps. The 391\,k point is a grouped-SSM variant whose best checkpoint came at 130\,k steps, and the 503\,k point is trained on the larger noise corpus. \textbf{Right}: PESQ-NB against algorithmic latency for the three \aspen{} models of \tab{tab:baselines}, here at 200\,k steps (\tab{tab:family}), and the published systems. The dotted line runs to the 15.875\,ms model of \tab{tab:baselines}, trained for 400\,k steps. We trained no 15.875\,ms model for 200\,k steps. The latency axis is logarithmic in $1+$latency. $*$: trained on the VoiceBank-DEMAND training pairs.}
\label{fig:crossover}
\end{figure*}

\subsection{Comparison with published systems}
\label{ssec:ladder}

Our main model, the 1.40\,M per-bin TCN at 7.875\,ms, leads both 32\,ms systems on every metric (\tab{tab:baselines}), and the 1.40\,M model at 3.875\,ms, about an eighth of their latency, does too. At 0\,ms the 1.40\,M model scores above our \slowfast{} reimplementation on all four metrics. The 15.875\,ms model reaches 19.01\,dB SI-SDR, the highest of any streaming system.

Three streaming baselines, at 24.875, 40 and 46.5\,ms, score higher than the main model on PESQ. Against the 46.5\,ms \atennuate{} the main model leads on SI-SDR and SCOREQ, and our 8.85\,M model matches it on PESQ-WB at one sixth of its latency and is higher by 2.9\,dB SI-SDR and 0.27 SCOREQ, but \atennuate{} leads by 0.043 PESQ-NB. \dfn{} at 40\,ms and LaCo-SENet at 24.875\,ms score above every \aspen{} model on PESQ. The main model trails \dfn{} on every metric and LaCo-SENet on PESQ and SCOREQ. LaCo-SENet is trained on the VoiceBank-DEMAND training pairs and uses about 30 times the computation of the 1.40\,M \aspen{} model, yet trails it by 1.0\,dB SI-SDR. Training on these pairs is a large advantage here, since the same \gtcrn{} architecture scores 0.374 PESQ-WB higher when trained on VoiceBank-DEMAND than on DNS3.

The 53\,k band-shared model exceeds the 48\,k \gtcrn{} by 0.176 PESQ-WB and 2.03\,dB SI-SDR at a quarter of its latency, but uses about 30 times its computation, and \gtcrn{} keeps a 0.10 SCOREQ lead.

We report SI-SDR and SCOREQ beside PESQ because of cases like MetricGAN+, which is trained against a learned PESQ estimate and reaches PESQ-WB 3.176 with an SI-SDR of 6.44\,dB, below that of the noisy input.

\subsection{Latency and model size}
\label{ssec:crossover}

Most of the PESQ-WB gain from latency comes in the first step. In \tab{tab:family}, where every model trains for 200\,k steps, each model scores higher at each longer latency, and the step from 0 to 3.875\,ms adds at least twice the PESQ-WB of the step on to 7.875\,ms. A 438\,k model at 3.875\,ms scores above the 8.85\,M model at 0\,ms, 20 times its size, on all three metrics.

Which estimator layout is better depends on model size (\fig{fig:crossover}, left). At 7.875\,ms the band-shared SSM leads at small sizes, by 0.234 PESQ-NB for the 53\,k model against the 39\,k per-bin model. Its curve then flattens, the per-bin TCN keeps improving up to 8.85\,M, and the two cross between about 270\,k and 450\,k parameters. Replicate runs with two or three seeds at six cells put the seed spread between 0.0004 and 0.047 PESQ-NB, which is why we give the crossover as a band.

At 0\,ms the 53\,k band-shared model matches a per-bin model eight times its size (2.330 against 2.337 PESQ-WB), and the 148\,k model matches the 1.40\,M per-bin model (2.395 against 2.399). Both trail on SI-SDR, by 0.6 and 0.8\,dB.

\begin{table}[t]
\centering
\caption{\aspen{} across model size and latency on the 824-file VoiceBank-DEMAND test set, all trained for 200\,k steps and verified at their latency. The 15.875\,ms model trains for 400\,k steps and appears in \tab{tab:baselines}.}
\label{tab:family}
\setlength{\tabcolsep}{5pt}
\begin{tabular}{@{}llrrr@{}}
\toprule
\textbf{Layout} & \textbf{Params} & \textbf{0\,ms} & \textbf{3.875\,ms} & \textbf{7.875\,ms} \\
\midrule
\multicolumn{5}{@{}l}{\itshape PESQ-WB} \\
per-bin & 39\,k   & 2.142 & 2.333 & 2.409 \\
        & 438\,k  & 2.337 & 2.646 & 2.726 \\
        & 1.40\,M & 2.399 & 2.736 & 2.843 \\
        & 4.47\,M & 2.471 & 2.835 & 2.915 \\
        & 8.85\,M & 2.558 & 2.909 & 2.982 \\
SSM     & 53\,k   & 2.330 & 2.552 & 2.605 \\
        & 148\,k  & 2.395 & 2.680 & 2.704 \\
\midrule
\multicolumn{5}{@{}l}{\itshape SI-SDR (dB)} \\
per-bin & 39\,k   & 13.71 & 15.33 & 16.51 \\
        & 438\,k  & 15.84 & 17.43 & 17.90 \\
        & 1.40\,M & 16.51 & 18.09 & 18.38 \\
        & 4.47\,M & 17.09 & 18.52 & 18.72 \\
        & 8.85\,M & 17.33 & 18.66 & 18.90 \\
SSM     & 53\,k   & 15.25 & 16.99 & 17.52 \\
        & 148\,k  & 15.70 & 17.53 & 17.97 \\
\midrule
\multicolumn{5}{@{}l}{\itshape SCOREQ} \\
per-bin & 39\,k   & 3.083 & 3.261 & 3.342 \\
        & 438\,k  & 3.294 & 3.724 & 3.815 \\
        & 1.40\,M & 3.417 & 3.912 & 4.001 \\
        & 4.47\,M & 3.538 & 4.043 & 4.064 \\
        & 8.85\,M & 3.614 & 4.088 & 4.109 \\
SSM     & 53\,k   & 3.279 & 3.700 & 3.744 \\
        & 148\,k  & 3.339 & 3.834 & 3.843 \\
\bottomrule
\end{tabular}
\end{table}

\subsection{Out-of-domain test sets}
\label{ssec:ood}

\begin{table*}[t]
\centering
\caption{PESQ-WB and SI-SDR on two test sets other than VoiceBank-DEMAND~\cite{dns2020,earswham}. $*$: trained on the VoiceBank-DEMAND training pairs. Bold marks the best result among systems not so trained, excluding the last row, a variant trained for 600\,k steps on a 7.5-fold larger noise corpus (\sect{sec:protocol}).}
\label{tab:ood}
\setlength{\tabcolsep}{5pt}
\begin{tabular}{@{}llrrrr@{}}
\toprule
 & & \multicolumn{2}{c}{\textbf{DNS2020, no reverb}} & \multicolumn{2}{c}{\textbf{EARS-WHAM v2}} \\
\cmidrule(lr){3-4}\cmidrule(lr){5-6}
\textbf{System} & \textbf{Latency} & \textbf{PESQ-WB} & \textbf{SI-SDR} & \textbf{PESQ-WB} & \textbf{SI-SDR} \\
\midrule
Noisy input & -- & 1.582 & 9.23 & 1.235 & 5.36 \\
\midrule
LaCo-SENet$^{*}$ & 24.875\,ms & 2.337 & 13.14 & 1.738 & 7.38 \\
\gtcrn{}-VCTK$^{*}$ & 32\,ms & 1.698 & 8.95 & 1.322 & 2.87 \\
\gtcrn{}-DNS3 & 32\,ms & 2.255 & 14.84 & 1.676 & 10.64 \\
\dfn{} & 40\,ms & 2.539 & 16.07 & 1.775 & 7.96 \\
\atennuate{} & 46.5\,ms & 2.743 & 13.61 & \textbf{1.872} & 9.01 \\
\midrule
\aspen{} 1.40\,M per-bin & 7.875\,ms & 2.647 & 16.71 & 1.556 & 10.32 \\
\aspen{} 8.85\,M per-bin & 7.875\,ms & 2.868 & 17.88 & 1.644 & 11.09 \\
\aspen{} 8.85\,M per-bin & 15.875\,ms & \textbf{2.948} & \textbf{18.01} & 1.703 & \textbf{11.49} \\
\midrule
\aspen{} 8.85\,M, larger corpus & 15.875\,ms & 3.022 & 18.59 & 1.990 & 12.76 \\
\bottomrule
\end{tabular}
\end{table*}

VoiceBank-DEMAND rewards training on its own data, so we also test on two other sets of 150 and 886 files (\tab{tab:ood}). DNS2020 shares noise sources with several training sets, including ours. EARS-WHAM, which pairs anechoic studio speech with recorded ambient noise, shares data with none of them, to our knowledge.

On DNS2020 without reverberation, the 15.875\,ms model leads every compared system on PESQ-WB and SI-SDR, by 0.205 and 1.9\,dB, at a third of the latency of the 46.5\,ms system. On EARS-WHAM it leads on SI-SDR by 0.86\,dB but trails three systems on PESQ-WB.

At 7.875\,ms the 8.85\,M model also leads all baselines on both metrics on DNS2020, and the 1.40\,M model trails only \atennuate{} on PESQ-WB. On EARS-WHAM the 8.85\,M model leads all baselines on SI-SDR and the 1.40\,M model trails only \gtcrn{}-DNS3, but on PESQ-WB both exceed only \gtcrn{}-VCTK. LaCo-SENet leads the 1.40\,M model by 0.442 PESQ-WB on VoiceBank-DEMAND and trails it by 0.311 on DNS2020.

The variant trained for 600\,k steps on a 7.5-fold larger corpus transfers better. It gains 0.29 PESQ-WB on EARS-WHAM and 0.07 on DNS2020 over the standard 15.875\,ms model and leads every system on both metrics on both sets. In domain it gains only 0.034 PESQ-WB (3.076 against 3.042).

On real recordings without clean references, scored with DNSMOS~\cite{dnsmos}, the 15.875\,ms model ranks third of six systems on the DNS4 blind set (859 clips) and fourth on DNS2020 real (300) and the DNS3 blind set (600). It is behind the 40 and 46.5\,ms systems and, on those two sets, \gtcrn{}-DNS3 (2.737 against 2.743 and 2.659 against 2.704). Every enhancer improves on the noisy input.

\subsection{Training data}
\label{ssec:shrink}

\begin{table}[t]
\centering
\caption{Training-data ablations, PESQ-WB on the 824-file test set, 200\,k steps. Each block compares with the control on its first line. Wide: $-12$ to 20\,dB SNR with synthetic noise. Narrow: 2.5 to 17.5\,dB, the test range, without it. The low-SNR rows use a separate $-10$ to $+5$\,dB bench. $*$: trained on the VoiceBank-DEMAND training pairs.}
\label{tab:ablate}
\setlength{\tabcolsep}{3.4pt}
\begin{tabular}{@{}llrr@{}}
\toprule
 & \textbf{Variant} & \textbf{PESQ-WB} & $\Delta$ \\
\midrule
\multicolumn{4}{@{}l}{\itshape Training recipe} \\
control & wide, 1.40\,M & 2.843 & -- \\
        & narrow, 1.40\,M & 2.907 & $+0.064$ \\
control & wide, 8.85\,M, low-SNR bench & 2.023 & -- \\
        & narrow, 8.85\,M, low-SNR bench & 1.839 & $-0.184$ \\
\midrule
\multicolumn{4}{@{}l}{\itshape Training data, 1.40\,M} \\
control & our mixtures          & 2.843 & -- \\
        & VoiceBank-DEMAND pairs$^{*}$ & 2.647 & $-0.196$ \\
\bottomrule
\end{tabular}
\end{table}

Our training recipe gives up some benchmark score to cover low SNRs (\tab{tab:ablate}). Narrowing the training SNR to the range of the test set and dropping synthetic noise adds 0.064 PESQ-WB on VoiceBank-DEMAND. On a low-SNR bench the same change costs an 8.85\,M model 0.184 PESQ-WB and 4.0\,dB SI-SDR, so we keep the wide recipe. Training only on VoiceBank-DEMAND material costs 0.196 PESQ-WB, which we attribute to that set being smaller and narrower than our mixtures. That model's validation score peaks after 84\,k of its 200\,k steps. A 7.5-fold larger noise corpus changed in-domain PESQ-NB by only 0.003 at 391\,k parameters.

\section{Deployment on an Arm microcontroller}
\label{sec:deploy}

We run \aspen{} on an Alif Ensemble E8, an Arm-based microcontroller for battery-powered devices, to measure hop timing and the cost of fixed-point arithmetic. The E8 has an Arm Cortex-M55 CPU and an Arm Ethos-U85 NPU with 256 MACs, both at 400\,MHz, and 8\,MB of on-chip SRAM. The overlap-add signal path runs on the Cortex-M55 and the estimator on the Ethos-U85. For the band-shared SSM the Cortex-M55 also runs the state-space recurrence, since the NPU has no operator for it.

\textbf{Hop timing.} At 0\,ms the 4.47\,M per-bin model completes every 1\,ms hop in at most 84\% of it, signal processing included, over three sessions of 10{,}000 hops of real speech. The 1.40\,M model at 7.875\,ms needs 0.41\,ms of NPU time per 2\,ms hop. For the band-shared models we add up the measured stages, in which the recurrence takes under 4 cycles per complex update with 16-bit state. By that count a 7.875\,ms hop takes 32\% of its period for the 53\,k model and 62\% for the 452\,k model, and the 53\,k model takes 66\% and 64\% of the 1\,ms hop at 0 and 3.875\,ms.

\textbf{Fixed point.} The models run with 8-bit weights and 16-bit activations (a16w8). On all 824 test files no per-bin model up to 4.47\,M parameters loses more than 0.025 PESQ-NB against its float version (\tab{tab:quant} lists the 200\,k-step models). With 8-bit activations the 438\,k models lose 0.10 to 0.59. For the band-shared SSM, a16w8 with 16-bit state costs the 53\,k model 0.006 PESQ-NB, no more than with float state, and its drift stays bounded over a 12-minute input. We check every compiled program against the TOSA reference model of the NPU's integer arithmetic. The NPU reads the reciprocal square root and the SiLU from 16-bit lookup tables, and splitting each table into a few input ranges brings every per-bin program within 0.7\,dB of the host graph. On silicon, every program we ran matches the reference model bit for bit.

\begin{table}[t]
\centering
\caption{Change in PESQ-NB from a16w8 post-training quantization (8-bit weights, 16-bit activations) of the per-bin models of \tab{tab:family}, relative to fp32, on all 824 VoiceBank-DEMAND test files. The host graph evaluates the reciprocal square root and the SiLU exactly, and emulating the NPU's 16-bit tables moves the values on the first 96 files by $-0.005$ to $+0.002$.}
\label{tab:quant}
\setlength{\tabcolsep}{5pt}
\begin{tabular}{@{}lrrr@{}}
\toprule
\textbf{Model} & \textbf{0\,ms} & \textbf{3.875\,ms} & \textbf{7.875\,ms} \\
\midrule
per-bin 39\,k   & $-0.010$ & $-0.024$ & $0.000$ \\
per-bin 438\,k  & $+0.005$ & $-0.001$ & $-0.023$ \\
per-bin 1.40\,M & $-0.010$ & $-0.022$ & $-0.014$ \\
per-bin 4.47\,M & $+0.043$ & $+0.048$ & $+0.031$ \\
\bottomrule
\end{tabular}
\end{table}

\textbf{Memory.} At 8-bit weights the 8.85\,M model does not fit in on-chip memory. Compiled with Arm's Vela, an 8.72\,M per-bin variant has 8.7\,MiB of weights and reads 4.5\,GB/s of them at 500 frames/s. A 107\,k band-shared export with 64 bands uses each weight about 65 times per frame and needs 135\,KiB and 69\,MB/s. Sharing the weights of alternate blocks cuts the 8.85\,M model to 1.50\,M stored weights for 0.096 PESQ-WB, but its weight traffic is unchanged, since each block still reads its weights every frame.

\section{Related work}
\label{sec:related}

\textbf{Low-delay filter banks.} Asymmetric analysis and synthesis windows were developed for low-delay noise reduction by Mauler and Martin~\cite{mauler2007} and by L\"ollmann and Vary~\cite{loellmann2007}. Wang et al. used dual windows for neural enhancement at 2\,ms~\cite{wang2023lowlatency}, and Wu and Braun compared low-latency mechanisms in one framework~\cite{wu2025ull}. \aspen{} adds the exact zero-latency FIR form and a latency test.

\textbf{Low-latency neural enhancement.} SlowFast-SSM~\cite{cheng2024slowfast} and Dementyev et al.~\cite{dementyev2025} filter in the time domain at or below a millisecond. LaCo-SENet~\cite{laco} sets its latency by padding a PrimeK-Net backbone~\cite{primeknet} asymmetrically in time. Offline systems such as MP-SENet~\cite{mpsenet} and SEMamba~\cite{semamba} lead VoiceBank-DEMAND, and MambAttention~\cite{mambattention} targets generalization to harder data.

\textbf{State-space models and band sharing.} Diagonal state-space layers~\cite{s4,s4d} provide long context with fixed state, and aTENNuate applies them to raw audio~\cite{atennuate}. Sub-band and band-split models share one network across frequency~\cite{fullsubnet,bsrnn,rnnoise}.

\textbf{Compact models.} GTCRN~\cite{gtcrn}, FSPEN~\cite{fspen} and LiSenNet~\cite{lisennet} reach below 100\,k parameters with frames of 20\,ms or more. Where they report parameters and MACs, we add weight reuse and state memory, which set memory traffic on embedded hardware~\cite{roofline,mcunet}.

\section{Conclusion}
\label{sec:conclusion}

Speech enhancement at hearing-device latencies does not require coarse frequency resolution. In \aspen{} the synthesis window alone sets the delay, so one overlap-add front end covers 0 to 7.875\,ms at a single resolution. Every latency is verified by a test that needs only a system's input and output, and we apply it to published systems as well. On VoiceBank-DEMAND the 1.40\,M model leads both 32\,ms baselines on every metric at 7.875\,ms, and again at 3.875\,ms, about an eighth of their latency. Out of domain, on DNS2020 without reverberation, the 8.85\,M model at 7.875\,ms leads every baseline on both PESQ-WB and SI-SDR, at about a sixth of the latency of the strongest one on PESQ-WB.

The results also show where to spend a small budget. At equal training, a 438\,k model at 3.875\,ms scores above a 0\,ms model 20 times its size, and below a few hundred thousand parameters one network shared across frequency bands is the better choice. These models suit embedded hardware. On an Alif Ensemble E8 a 4.47\,M model at 0\,ms completes every 1\,ms hop in real time, signal processing included, and 8-bit weights with 16-bit activations cost the per-bin models up to that size at most 0.025 PESQ-NB. Next we will add dereverberation to the training recipe and measure energy on hardware.

\begingroup\fontsize{6.6pt}{7.6pt}\selectfont

\endgroup

\end{document}